\let\KernelLabelBeforeRevtex\label
\documentclass[
    aps,
    10pt,
    preprintnumbers,
    twocolumn,
    showkeys,
    superscriptaddress,
    showpacs,
    nofootinbib,
    longbibliography,
    pra,
    notitlepage,
    floatfix
]{revtex4-1}
\let\label\KernelLabelBeforeRevtex

\usepackage[utf8]{inputenc}
\usepackage[stretch=25]{microtype}
\usepackage{mathtools}
\usepackage{csquotes}
\usepackage{amsmath}
\usepackage{amsthm}
\usepackage{amsfonts}
\usepackage[caption=false]{subfig}
\usepackage{graphicx}
\usepackage[percent]{overpic}
\usepackage{placeins}
\usepackage{setspace}
\usepackage{verbatim}
\usepackage{bbm}
\usepackage{slashed}
\usepackage[colorlinks=true,linkcolor=blue,citecolor=blue,urlcolor=blue]{hyperref} 
\usepackage{xcolor}

\newtheorem{theorem}{Theorem}

\newtheorem{lemma}{Lemma}

\newcommand{\Tr}{\operatorname{Tr}}
\newcommand{\tr}{\operatorname{tr}}
\newcommand{\Var}{\operatorname{Var}}
\newcommand{\EE}{\mathbb E}
\newcommand{\ket}[1]{\lvert #1\rangle}
\newcommand{\bra}[1]{\langle #1\rvert}
\newcommand{\PE}{P_E}
\newcommand{\PO}{P_O}
\newtheorem{proposition}[theorem]{Proposition}
\begin{document}
\raggedbottom

\title{Limits of reduced-state information for reliable work extraction\texorpdfstring{\\}{ }from fermionic systems under quadratic control}
\author{Mikhail Umanskii}
\email[]{mix.umanskiy@gmail.com}
\affiliation{Russian Quantum Center, Bolshoy Bulvar 30, bld. 1, Skolkovo, Moscow 121205, Russia}
\affiliation{Moscow Institute of Physics and Technology, Institutsky lane 9, Dolgoprudny, Moscow region, 141700, Russia}
\author{Nataliya Arefyeva}
\email[]{arefnat8@gmail.com}
\affiliation{Russian Quantum Center, Bolshoy Bulvar 30, bld. 1, Skolkovo, Moscow 121205, Russia}
\affiliation{Faculty of Physics, M.V.Lomonosov Moscow State University, Leninskie Gory, Moscow 119991, Russia}
\date{18 December 2026}

\begin{abstract}
For every fixed order $d$ and arbitrarily large particle numbers $N$, we construct pairs of pure $N$-fermion states whose particle reduced density matrices agree through order $d$. Their first $d$ work moments agree under every common number-conserving quadratic drive. In a battery with two flat energy bands every drive that maximizes mean extracted work guarantees an output proportional to $N$ from one state. The same drive risks supplying energy to the other state with probability at least $1/3$. Even without a mean constraint, particle--hole symmetry rules out every positive work target at $90\%$ confidence for the latter state. A single bit of information from a collective measurement lets us choose a drive that guarantees positive work for both states. On a ladder of paired energy levels, a separate construction shows how input risk persists near maximum mean extraction as a correlated region grows. If a cell in this construction has a nonzero probability of occupying only odd modes, the minimum input risk at maximum mean decays exponentially with the number of independent copies. We simulate trajectories to illustrate individual energy transfers between a four-fermion battery and a monitored oscillator.
\end{abstract}

\maketitle

\section{Introduction}\label{sec:intro}
A quantum battery can deliver work on average and still draw energy from the drive on individual runs. Can we tell from its reduced density matrices whether a drive that maximizes the mean ever incurs such a loss? We study an isolated fermionic battery driven by a cyclic, number-conserving quadratic Hamiltonian. We define extracted work $w$ as the decrease in battery energy recorded by two projective measurements. The risk of work input is the probability of $w<0$. Zero work counts as neither a loss nor a positive delivery.

The one-body density matrix after the first measurement determines the mean work under every such drive. Two pure preparations can have identical one-body matrices, the same sharp initial energy and the same unrestricted ergotropy, yet differ in input risk under \emph{every} drive that maximizes the mean. In our simplest example, one preparation always delivers positive work at maximum mean, while the other requires an input in $25\%$ of runs. Maximizing the mean fixes where the drive sends an entire orbital subspace. The possible final energies depend on how many particles occupy that subspace together.

For any fixed order $d$, we construct pairs whose particle reduced density matrices agree through order $d$. Their first $d$ work moments agree under every common quadratic drive. Even if each preparation can use its own drive and sacrifice any amount of mean work, one can deliver work proportional to the particle number with certainty while the other cannot meet any positive target with $90\%$ probability. A single bit from a collective measurement lets us choose a drive that guarantees positive work for both.

The passive-state construction gives the largest mean energy decrease under unrestricted unitary control, the ergotropy, and permits an analysis of work fluctuations~\cite{Allahverdyan2004}. For noninteracting fermions, the reduction to the one-body matrix and the rule of sorting occupations and mode energies in opposite orders are known in a quench-and-equilibration setting~\cite{PerarnauLlobet2016}. Fermionic Gaussian passivity has also been studied for a Majorana control class that includes pairing~\cite{OnumaKaluMann2018}. We restrict the dynamics to number-conserving orbital rotations. Deterministic two-measurement extraction under unrestricted control~\cite{SalviaGiovannetti2024}, Gaussian charging precision and work fluctuations~\cite{FriisHuber2018}, and expected-utility optimization~\cite{FrancicaDellAnna2024} address objectives beyond the mean. Cavina \emph{et al.}~\cite{Cavina2016} optimize the probability of reaching or exceeding a prescribed work threshold at fixed mean work for processes satisfying the Jarzynski equality. We study both the probability of work input at a prescribed minimum mean and the amount deliverable at a prescribed confidence.

Equal mean performance can already conceal reliability differences. Mohan \emph{et al.} derive process-dependent bounds on work and power fluctuations, with an example in which the work noise-to-signal ratio vanishes~\cite{Mohan2026}. In the noiseless limit of Rinaldi \emph{et al.}'s comparison~\cite{Rinaldi2026}, the Fock state and the phase-randomized squeezed coherent state have the same quadrature covariance at equal mean photon number but different density-operator spectra. Related studies examine recharge correlations and symmetry-sector accessibility~\cite{Xu2026}, a common asymptotic extraction rate with different battery-fidelity error exponents~\cite{Zeng2026}, and equal scalar work resources with different bosonic Williamson occupation profiles~\cite{Li2026}. We hold the entire mean-work function and the unrestricted ergotropy fixed and compare input risks across all quadratic mean optimizers.

Distinct states can have identical expectation values for all two-body observables, as the quantum-marginal literature shows~\cite{Ocko2011}. Work extraction from unknown sources~\cite{Safranek2023} and ergotropy certification from limited observables~\cite{Pagliaro2026} ask how much useful work can be certified with incomplete information. Here the question is how much that information tells us about losses on individual runs. Collective operations on independent copies can suppress work fluctuations~\cite{PerarnauLlobetUzdin2019}. With global quadratic control, the risk gap persists as we enlarge a fixed number of correlated blocks. For independent cells in this family, the minimum risk at maximum mean decays exponentially with the number of cells if the configuration with all particles in odd modes has positive probability.

Section~\ref{sec:model} defines the two reliability criteria. Section~\ref{sec:pair} gives the simplest pair of preparations, and Sec.~\ref{sec:trajectories} illustrates individual transfers to a monitored oscillator. Section~\ref{sec:delivery} treats work delivery at fixed confidence, first with a fixed drive and then with feedback. Section~\ref{sec:risk} asks how far the risk can fall if we relax the mean constraint. It also compares a growing correlated region with independently prepared cells. Section~\ref{sec:discussion} discusses the implications for a complete operating cycle.

\section{Model and definitions}\label{sec:model}

The battery contains $N\geq2$ fermions in $2N$ modes. The operator $c_a^\dagger$ creates a fermion in mode $a$, $c_a$ annihilates it, and $n_a=c_a^\dagger c_a$ counts its occupation. We denote the battery Hamiltonian at both endpoints of a cyclic drive by $H$ and its one-particle matrix by $h$, so $H=\sum_{a,b}h_{ab}c_a^\dagger c_b$. Our first example is a ladder of degenerate pairs. In units of the one-particle bandwidth, its Hamiltonian is
\begin{equation}
 H_0=\frac{1}{N-1}\sum_{j=0}^{N-1}j\,(n_{2j}+n_{2j+1}).
 \label{eq:ladder}
\end{equation}
We write $h_0$ for the one-particle matrix of $H_0$. During the stroke an external drive changes the mode energies and couplings through $H(t)=\sum_{a,b}h_{ab}(t)c_a^\dagger c_b$, with $h(t)$ Hermitian. We allow any orbital rotation $U\in U(2N)$. Its action $V_U$ on the battery fixes the vacuum and satisfies $V_U c_a^\dagger V_U^\dagger=\sum_b U_{ba}c_b^\dagger$. The battery is isolated during the drive except in the controller model of Sec.~\ref{sec:trajectories}.

We measure the total battery energy immediately before and after the stroke. If the outcomes are $e$ and $f$, respectively, the extracted work is $w=e-f$. For an initial density matrix $\rho$ and projectors $\Pi_e$ onto the full energy eigenspaces of $H$, the joint probability is~\cite{Talkner2016}
\begin{equation}
 P_\rho(e,f\mid U)=\Tr[\Pi_f V_U\Pi_e\rho\Pi_e V_U^\dagger].
 \label{eq:tpm}
\end{equation}
The first measurement preserves coherence within each degenerate eigenspace. When the outcome is ignored, the state becomes $\sigma=\sum_e\Pi_e\rho\Pi_e$. Its one-body density matrix $\gamma_{ab}=\Tr(\sigma c_b^\dagger c_a)$ determines both the mean work and its maximum,
\begin{equation}
 \begin{aligned}
 \langle w\rangle_\rho(U)&=\tr[h(\gamma-U\gamma U^\dagger)],\\
 M_\rho&=\max_U\langle w\rangle_\rho(U).
 \end{aligned}
 \label{eq:mean}
\end{equation}
Here $\Tr$ is the many-body trace and $\tr$ is the one-particle trace, with $\tr\gamma=N$. For a pure preparation $\ket X$ we write $X$ for $\ket X\bra X$ in state arguments and subscripts.

If all unitaries $V$ in the fixed-$N$ sector are available, the largest mean energy decrease of a state $\tau$ is its ergotropy $\mathcal W_N(\tau)=\Tr(H\tau)-\min_V\Tr(HV\tau V^\dagger)$. These quantities refer to a single stroke. A full cycle must also account for preparation, readout and memory reset.

We use two criteria for reliability. First, the input risk of $U$ is $R_\rho(U)=\Pr_\rho(w<0\mid U)$. We minimize it over drives with $\langle w\rangle_\rho(U)\geq aM_\rho$ for a fixed $0<a\leq1$. Second, we ask how much work a drive can deliver with probability at least $\alpha$, where $0<\alpha\leq1$. We define
\begin{equation}
 L_\alpha(\rho;H)=\sup\{x\geq0\mid \exists\,U:\ \Pr\nolimits_\rho(w\geq x\mid U)\geq\alpha\}.
 \label{eq:reliable-work}
\end{equation}
This criterion is the analogue of $\varepsilon$-guaranteed work~\cite{Egloff2015}, with $\varepsilon=1-\alpha$, for an isolated fermionic battery under quadratic control. There is no mean constraint in Eq.~\eqref{eq:reliable-work}. The identity gives zero work with certainty, avoiding input while failing every positive target. We may optimize the drive separately for each known preparation. Unless feedback is allowed, we choose it before the run, independently of the measurement record. At a fixed target $x$, randomization averages the success probabilities of the constituent drives and therefore leaves $L_\alpha$ unchanged.

\section{Equal mean work and unequal input risk}\label{sec:pair}

Take $N=4k$, with integer $k\geq1$, and place one fermion in each pair. The Slater determinant $\ket E$ occupies every even mode and $\ket O$ every odd mode. For a subset $S\subseteq\{0,\ldots,N-1\}$ of pair labels, let $\ket{I_S}$ occupy the odd member of pair $j$ if $j\in S$ and the even member otherwise. We order creation operators by increasing mode index. Compare the cat state $\ket C$ with the state $\ket D$ of fixed odd occupation,
\begin{equation}
 \ket C=\tfrac12(\sqrt3\ket E+\ket O),\quad
 \ket D=\binom Nk^{-1/2}\sum_{|S|=k}\ket{I_S}.
 \label{eq:states}
\end{equation}
Each odd mode occurs in a fraction $k/N=1/4$ of the terms of $D$. Thus $C$ and $D$ have the same single-mode occupations. Their off-diagonal one-body matrix elements vanish. A bilinear $c_b^\dagger c_a$ replaces at most one occupied mode, whereas distinct terms in $D$ differ by at least two replacements, and $E$ and $O$ differ by $N$. With $\PE,\PO$ the even- and odd-orbital projectors, both one-body matrices are
\begin{equation}
 \gamma=\tfrac34\PE+\tfrac14\PO .
 \label{eq:gamma}
\end{equation}
Both preparations have sharp energy $E_i=\sum_{j=0}^{N-1} j/(N-1)=N/2$. In the ground state both modes of each of the lowest $m=N/2$ pairs are occupied. The energy drop from $E_i$ to the ground state is $\Delta/(N-1)$, where $\Delta=m^2$ is the drop in unscaled ladder units. This is the unrestricted ergotropy of either pure state.

To maximize the mean work, set $P=U\PE U^\dagger$ and let $L$ project onto the $N$ lowest modes. The final one-body matrix is $I/4+P/2$. Its energy is minimized exactly when $P=L$, since the highest filled level lies strictly below the lowest unfilled one. Every optimizer therefore sends the even subspace to the low modes and the odd subspace to the high modes. Equation~\eqref{eq:mean} gives the common maximum $M_C=M_D=M_0=\Delta/[2(N-1)]$. The controller can still rotate orbitals within either output subspace.

\begin{proposition}[Work at every mean optimum]\label{prop:pair}
Every mean-optimal drive gives $C$ the outcomes $w=+2M_0$ and $w=-2M_0$ with probabilities $3/4$ and $1/4$, respectively, and extracts strictly positive work from $D$. One orbital permutation delivers $M_0$ from $D$ with certainty.
\end{proposition}
\begin{proof}
A completely filled subspace of dimension $N$ supports a unique $N$-particle determinant. Hence $E$ ends in the ground state and $O$ in the highest-energy state, independently of the rotations within each subspace. The spectrum is symmetric about $E_i$, which gives the two work values for $C$.

For $D$, the total odd occupation $K=\sum_{j=0}^{N-1}n_{2j+1}$ equals $k$ on every component. At a mean optimum a sector with $K=\kappa$ has $\kappa$ particles in the high modes. Its largest final energy is obtained by filling the highest available $N-\kappa$ low modes and the highest $\kappa$ high modes. Relative to the filled low determinant, this removes the $\kappa$ lowest one-particle energies and adds the $\kappa$ highest. The minimum unscaled work in the sector is
\begin{equation}
 \begin{aligned}
 F_N(\kappa)&=m^2-\kappa(2m-1)+2\sum_{u=0}^{\kappa-1}\lfloor u/2\rfloor\\
       &=m^2-2m\kappa+\lceil \kappa^2/2\rceil .
 \end{aligned}
 \label{eq:sector}
\end{equation}
For $\kappa=k$ this gives $w\geq\lceil k^2/2\rceil/(N-1)\geq M_0/4>0$. Finally, the sorting permutation $2j\mapsto j$, $2j+1\mapsto N+j$ puts each odd replacement exactly $m$ unscaled units above its even partner. Since $D$ has $k$ replacements, its work is $(\Delta-km)/(N-1)=M_0$.
\end{proof}
The same mean occupation $N/4$ thus has two very different origins. In $C$ the odd-mode count $K$ is either zero or $N$, with variance $3N^2/16$. In $D$ it is always $N/4$. Equation~\eqref{eq:gamma} fixes the mean of $K$ and leaves these fluctuations undetermined.

\begin{figure*}[t]
 \centering\includegraphics[width=\textwidth]{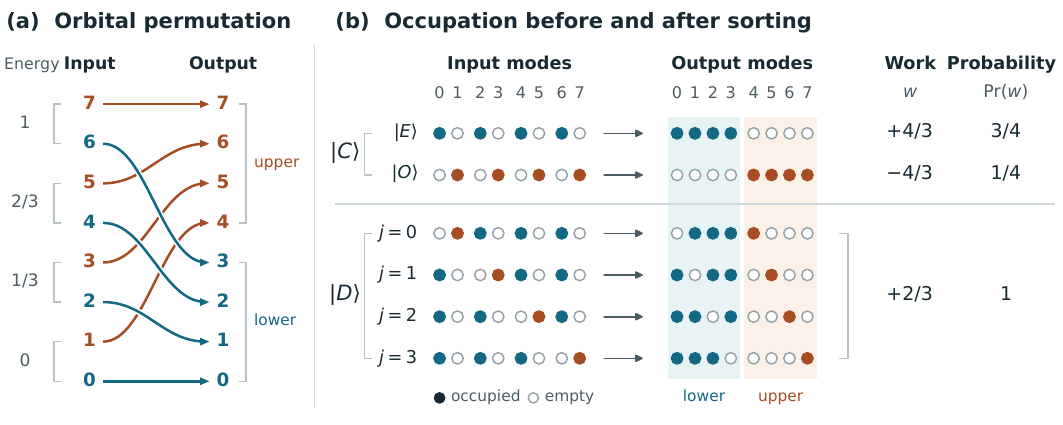}
 \caption{A mean-optimal drive for four fermions in eight modes. (a) The arrows map the even inputs onto the four lowest modes and the odd inputs onto the four highest. Each bracket on the left groups two orbitals of equal energy. (b) Each row shows one term in the superpositions of Eq.~\eqref{eq:states}. The two rows of $C$ have input amplitudes $\sqrt{3}/2$ and $1/2$. The four rows of $D$ each have input amplitude $1/2$, with $j$ marking the pair whose odd mode is occupied. Filled circles follow occupied orbitals through the drive. All rows start at energy $2$. The last two columns give the work outcomes and their probabilities. All four components of $D$ deliver $2/3$.}
 \label{fig:orbital-sorting}
\end{figure*}

Figure~\ref{fig:orbital-sorting} follows the sorting permutation for $N=4$. The four particles in $\ket E$ fill the lowest four output modes, giving the ground-state energy $2/3$. Those in $\ket O$ fill the highest four, giving energy $10/3$. In each component of $D$, the drive leaves a hole in lower mode $j$ and fills upper mode $4+j$. These modes differ in energy by $2/3$ for every $j$, so all four components end at energy $4/3$ and deliver the same work.

\begin{figure*}[t]
 \centering\includegraphics[width=0.92\textwidth]{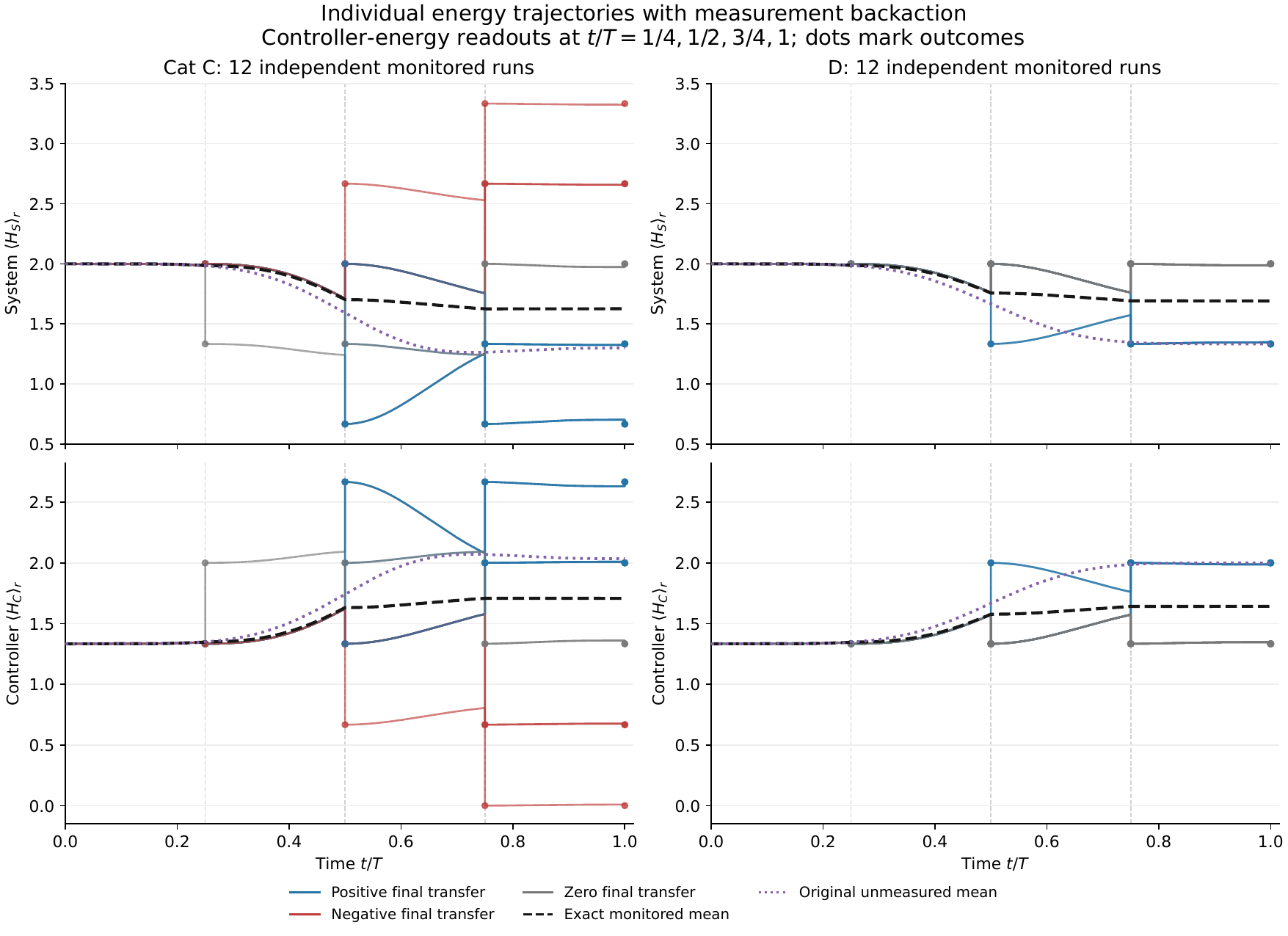}
 \caption{Energy exchange in 12 independently sampled runs for each preparation, $C$ (left) and $D$ (right). The top and bottom rows show the conditional battery energy ($H_S=H_0$) and controller energy ($H_C=\omega b^\dagger b$) for the same readout record $r$. Dots mark the energies at each readout. Blue, red and gray indicate positive, negative and zero final transfer to the controller. Coincident paths overlap. The black dashed curve gives the exact monitored ensemble mean, and the purple dotted curve gives the mean without intermediate readouts.}
 \label{fig:trajectory}
\end{figure*}

\section{Four fermions and a monitored controller}\label{sec:trajectories}

For $N=4$ the ideal ladder gives $E_i=2$ and $M_0=2/3$. A pulse that exchanges modes $1\leftrightarrow4$ and $3\leftrightarrow6$ also maps the even subspace onto the lowest four modes. Each downhill hop releases $2/3$. For $D$ there is exactly one net downhill hop, giving $w=2/3$ with certainty. For $C$ two particles move downhill with probability $3/4$ and two move uphill with probability $1/4$. Both preparations deliver $2/3$ on average, although $C$ can draw energy from the drive.

To follow the energy as it leaves or enters the battery, we replace the external swaps by a coupling to a harmonic oscillator. Each downhill hop creates one oscillator quantum. With $\hbar$ and the peak coupling set to one, the joint Hamiltonian is
\begin{align}
 H_{\rm tot}(t)&=H_0+\omega b^\dagger b+g(t)(A b^\dagger+A^\dagger b),\nonumber\\
 A&=c_1^\dagger c_4+c_3^\dagger c_6,\qquad \omega=2/3,\nonumber\\
 g(t)&=\sin^2(\pi t/T),\qquad T=\pi/\sqrt3 .
 \label{eq:receiver}
\end{align}
Here $b$ annihilates an oscillator quantum. The oscillator starts in the number state $\ket{2}$, so it can either absorb or supply energy. Its bare energy plus the battery energy is sharp at $10/3$. Each interaction term commutes with this sum and $g$ vanishes at the endpoints. A change in the controller number from 2 to $s$ therefore records a battery energy decrease $w_{\rm rec}=\omega(s-2)$. The pulse is externally timed. The oscillator becomes correlated with the fermions, and the trilinear interaction in Eq.~\eqref{eq:receiver} extends the system-only quadratic control assumed in Proposition~\ref{prop:pair}.

Figure~\ref{fig:trajectory} follows the energy of each subsystem when the controller number is read at $T/4,T/2,3T/4$ and $T$. Between readouts the joint state evolves unitarily under $H_{\rm tot}$. At each readout a number $s$ is drawn with its Born probability and the state is projected onto that oscillator-number subspace, leaving the fermionic degrees of freedom unresolved. A vertical change on a path is the update of its conditional mean at a readout. Energy conservation pairs each observed rise in controller energy with an equal fall in battery energy.

With these readouts, $C$ draws energy from the controller with probability $0.131637$. For $D$ the transfer is $+2/3$ with probability $0.463509$ and zero otherwise. The mean energies gained by the controller are $0.3740$ for $C$ and $0.3090$ for $D$. These probabilities and means come from enumerating all sequential measurement records in the exact 16-dimensional reachable sector. Nonselective density-matrix propagation gives the same final number laws to within $3\times10^{-16}$. The 12 sample paths per state illustrate individual transfers.

Omitting the intermediate measurements raises the probability that $C$ draws energy to $0.248759$ and restores certain transfer of $2/3$ for $D$. Thus intermediate observation changes both the risk of input and the chance of positive delivery. The simulation accounts for exchanged bare energy and excludes the readout apparatus and its reset.

\section{Work delivery at fixed confidence}\label{sec:delivery}

We return to the isolated battery. Could a drive that extracts less work on average meet a positive target more often? To bound $L_\alpha$ we need to consider every orbital rotation, including those chosen specifically for the less reliable preparation. We obtain such a bound using particle--hole symmetry.

\subsection{Particle--hole reflection}

At half filling the complement of an occupied set of modes is another $N$-particle configuration. Let the antiunitary $\mathcal C$ conjugate coefficients in the determinant basis and send $\ket I$ to $\operatorname{sgn}(I,I^c)\ket{I^c}$, where the sign is the parity of the permutation that orders the two concatenated lists of occupied modes, accounting for fermionic antisymmetry. For a state $\rho$, denote the corresponding particle-hole conjugated state $\rho^{\rm c}=\mathcal C\rho\mathcal C^{-1}$. Set $D_{\rm tr}(\rho,\tau)=\tfrac12\|\rho-\tau\|_1$ as the distance between two states.

\begin{lemma}[Probability of positive work]\label{lem:work-reflection}
For every number-conserving quadratic drive with a common one-particle endpoint $h$,
\begin{equation}
 \Pr\nolimits_\rho(w>0\,{|}\,U)+\tfrac12\Pr\nolimits_\rho(w=0\,{|}\,U)
 \leq \tfrac12[1+D_{\rm tr}(\rho,\rho^{\rm c})].
 \label{eq:work-reflection}
\end{equation}
For a pure preparation the right-hand side is $(1+\sqrt{1-c^2})/2$, where $c=|\langle\psi|\mathcal C\psi\rangle|$.
\end{lemma}
\begin{proof}
Complementary minors of $U$ give~\cite[Appendix~C]{OszmaniecZimboras2017}
\[
 \mathcal C V_U=\overline{\det U}\,V_U\mathcal C.
\]
The energies of complementary determinants add to $\tr h$ in the energy basis. The rotation identity makes this reflection valid in every orbital basis~\cite{Zirnbauer2021}. Thus $\mathcal C$ interchanges $\Pi_e$ and $\Pi_{\tr h-e}$ and leaves the rotation unchanged up to phase. Applying it to both energy measurements in Eq.~\eqref{eq:tpm} reverses the sign of $w$, even for an invasive first measurement. The event $w>0$ has probability $p_+$ on $\rho$ and $p_-$ on $\rho^{\rm c}$, where $p_\pm=\Pr_\rho(\pm w>0\mid U)$. The difference of these probabilities is bounded by the trace distance. Substituting $p_-=1-p_+-\Pr_\rho(w=0\mid U)$ gives the lemma.
\end{proof}
For $C$ in Eq.~\eqref{eq:states}, $c=\sqrt3/2$, hence $p_+\leq3/4$ under every drive. Sorting attains this ceiling and delivers $M_0$ with certainty on $D$. Even when we choose the drive separately for each preparation, $L_\alpha(C;H_0)=0$ and $L_\alpha(D;H_0)\geq M_0$ at any confidence $\alpha>3/4$.

\subsection{Matching reduced states and work moments}\label{sec:blocks}

\begin{figure*}[t]
 \centering\includegraphics[width=\textwidth]{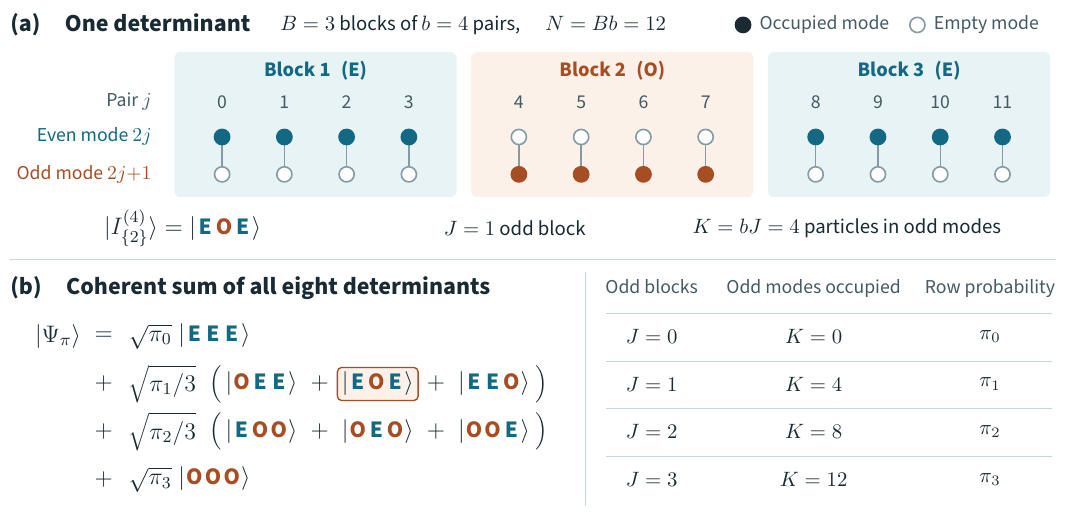}
\caption{Block construction for $B=3$ blocks of $b=4$ pairs, containing $N=Bb=12$ fermions. (a) Each column represents a pair of modes containing one fermion. An $\mathsf{E}$ ($\mathsf{O}$) block occupies all its even (odd) modes. Filled and open circles denote occupied and empty modes. The illustrated determinant has only the middle block selected, giving $J=1$ odd block and $K=bJ=4$ particles in odd modes. (b) Expansion of the pure state $\ket{\Psi_\pi}$ into all eight determinants, grouped by $J$. Each determinant in a group has amplitude $\sqrt{\pi_J/\binom{3}{J}}$, so the total probability of that group is $\pi_J$, with $\sum_{J=0}^{3}\pi_J=1$. The highlighted term corresponds to the configuration in (a).}
\label{fig:block-state}
\end{figure*}

Measuring the variance of $K$ distinguishes $C$ from $D$. To make even this test inconclusive, we control how many groups of pairs occupy their odd modes together. Partition the $N=Bb$ pairs into $B$ blocks of $b$ pairs. A selected block occupies all its odd modes, and every other block occupies its even modes. Let $J$ be the number of selected blocks and $\pi_j=\Pr(J=j)$. Give the same amplitude to all subsets $S$ of a given size. With $\ket{I_S^{(b)}}$ the corresponding ordered determinant, the pure state is
\begin{equation}
 \ket{\Psi_\pi}=\sum_{J=0}^B\sqrt{\frac{\pi_J}{\binom BJ}}\sum_{|S|=J}\ket{I_S^{(b)}} .
 \label{eq:block-state}
\end{equation}
At fixed $J$ every subset is equally likely. The probability that $s$ specified distinct blocks are all odd is $\EE[(J)_s]/(B)_s$, where $(x)_s=x(x-1)\cdots(x-s+1)$. By inclusion--exclusion, moments through degree $d$ determine the probabilities of all occupation patterns on at most $d$ blocks. Distinct determinants differ by at least $b$ occupied-mode replacements. If $b>d$, their cross terms vanish for every operator with at most $d$ creation and $d$ annihilation operators. Matching the first $d$ count moments thus matches the full particle reduced density matrices through order $d$, including their off-diagonal entries. This construction is illustrated in Figure \ref{fig:block-state}.

For a sharp initial energy $E_i$, the $s$th measured work moment is
\begin{equation}
 \EE_\rho[w^s\mid U]=\Tr\!\left\{\rho\left[E_i I-
       \sum_{a,b}(U^\dagger hU)_{ab}c_a^\dagger c_b\right]^s\right\}.
 \label{eq:moment-order}
\end{equation}
Normal ordering gives terms with at most $s$ creation and $s$ annihilation operators. Consequently the matched states agree in their first $d$ work moments under every common drive.

\subsection{An explicit pair with equal mean and variance}

\begin{figure*}[t]
 \centering\includegraphics[width=0.85\textwidth]{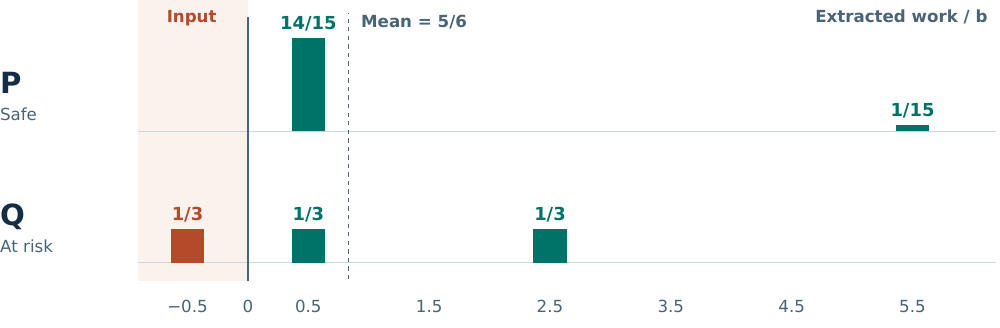}
 \caption{Work in units of $b$ at every mean optimum for the eleven-block preparations $P_\star$ (P) and $Q_\star$ (Q). Bars show the exact probabilities from Eq.~\eqref{eq:eleven-laws}. Both distributions of $w$ have mean $5b/6$ (dashed line) and variance $14b^2/9$. Only $Q_\star$ has weight in the shaded region ($w<0$).}
 \label{fig:eleven}
\end{figure*}

Take $N$ even and consider two flat bands with energies zero and one and $N$ modes each. The endpoint Hamiltonian is
\begin{equation}
 H_{\rm b}=\sum_{j=N/2}^{N-1}(n_{2j}+n_{2j+1}).
 \label{eq:two-band-endpoint}
\end{equation}
Denote its one-particle matrix by $h_{\rm b}$. Every component of Eq.~\eqref{eq:block-state} has energy $N/2$. The ground energy is zero, so all these pure states have unrestricted ergotropy $N/2$.

Take $B=11$ blocks of $b$ pairs each, $b$ a positive multiple of four, and $N=11b$. Let $P_\star,Q_\star$ denote the pure preparations specified by the following probabilities for the number $J$ of odd blocks.
\begin{equation}
 \begin{gathered}
 \begin{array}{c|rrrr}
   & J=0 & J=3 & J=5 & J=6\\ \hline
 P_\star&1/15&0&14/15&0\\
 Q_\star&0&1/3&1/3&1/3
 \end{array}\\[3pt]
 \EE J=\frac{14}{3},\qquad \EE J^2=\frac{70}{3}.
 \end{gathered}
 \label{eq:eleven-laws}
\end{equation}
The two moments fix the one- and two-block occupation probabilities. Distinct determinants differ by at least $b$ replacements, so the argument of Sec.~\ref{sec:blocks} gives identical one- and two-body matrices. Equation~\eqref{eq:moment-order} then gives equal means and variances under every common drive.

For these states, and for the general construction below, put $q_{\rm b}=(\EE J)/B<1/2$. Each odd orbital has occupation $q_{\rm b}$ and each even orbital has occupation $1-q_{\rm b}$. The final mean energy is
\begin{equation}
 N q_{\rm b}+(1-2q_{\rm b})\tr(h_{\rm b}U\PE U^\dagger).
 \label{eq:band-minimum}
\end{equation}
The trace vanishes exactly when the even subspace maps onto the lower band. The drive then maps each sector with $K=bJ$ particles in odd modes to the sector with the same number in the upper band. Its work is
\begin{equation}
 w=b(B/2-J).
 \label{eq:band-law}
\end{equation}

In Fig.~\ref{fig:eleven} the smallest output from $P_\star$ is $b/2$, while $Q_\star$ requires an input of $b/2$ with probability $1/3$. Can a different drive deliver strictly positive work from $Q_\star$ in at least $90\%$ of runs?

For even $b$ and the nonnegative amplitudes in~\eqref{eq:block-state}, complementation exchanges counts $J$ and $B-J$. All ordering signs agree because flipping a block changes the sum of occupied orbital indices by $\pm b$. Summing over complementary subsets gives
\begin{equation}
 c=\sum_{J=0}^{B}\sqrt{\pi_J\pi_{B-J}} .
 \label{eq:complement-mass}
\end{equation}
For $Q_\star$ only $J=5$ and $6$ contribute, giving $c=2/3$. Lemma~\ref{lem:work-reflection} bounds the probability of positive work by $(3+\sqrt5)/6\simeq0.873$ for every drive. In units of the band gap,
\begin{equation}
 L_{0.90}(P_\star;H_{\rm b})\geq N/22,\qquad
 L_{0.90}(Q_\star;H_{\rm b})=0 .
 \label{eq:eleven-delivery}
\end{equation}
The sorting drive guarantees the first bound. For $Q_\star$ no positive target reaches $90\%$ confidence, and the identity attains zero with certainty.

\subsection{Zero versus extensive output at every fixed order}

The states $P_\star$ and $Q_\star$ agree on all one- and two-body expectation values. These fix the mean and variance of the odd-mode count $K$ but leave its distribution undetermined. Although $K$ is a sum of one-body operators, its spectral projectors are collective. For the eleven-block pair in Eq.~\eqref{eq:eleven-laws}, the only value of $K=bJ$ above $N/2$ is $6b$. It occurs with probability zero for $P_\star$ and $1/3$ for $Q_\star$. Section~\ref{sec:feedback} uses this threshold for feedback.

The bound on positive work comes from a different property of $Q_\star$. The complementary counts $J=5$ and $J=6$ carry equal weight, which gives the overlap $c=2/3$ in Eq.~\eqref{eq:complement-mass}. We now show how to keep this overlap at least as large while matching count moments through any prescribed order $d$.

\begin{theorem}[Reliable work at fixed confidence]\label{thm:availability}
Fix an integer $d\geq1$. Take $B=8d^2-1$, $b>d$ a multiple of four, and $N=Bb$. For the two-band Hamiltonian~\eqref{eq:two-band-endpoint} there are pure $N$-fermion preparations $P_d,Q_d$ with sharp energy $N/2$ and unrestricted ergotropy $N/2$. Their particle reduced density matrices agree through order $d$, and their first $d$ work moments agree for every common number-conserving quadratic drive. Yet
\begin{equation}
 \boxed{\displaystyle
 L_{0.90}(P_d;H_{\rm b})\geq \frac{N}{2B},\qquad
 L_{0.90}(Q_d;H_{\rm b})=0 .}
 \label{eq:delivery-separation}
\end{equation}
Every mean optimizer delivers at least $b/2$ from $P_d$ with certainty and must supply $b/2$ to $Q_d$ with probability greater than $1/3$. Even with no constraint on the mean, the probability of strictly positive work from $Q_d$ is at most $(3+\sqrt5)/6$.
\end{theorem}
\begin{proof}
Write $y=(B+1)/2-J$. The two counts nearest to $B/2$ have $y=0,1$, and the work in~\eqref{eq:band-law} is $b(y-1/2)$. We construct a law supported on $y\geq1$ and a second law with equal mass at $0$ and $1$.

We adapt the square-node construction in the proof of Lemma~3.1 of Bun and Thaler~\cite{BunThaler2016}. Bun, Kothari and Thaler~\cite{BunKothariThaler2020} construct related weights in Proposition~4.3 and use them in Proposition~4.5 to obtain a dual polynomial for Boolean OR. Let $y_0=1$ and $y_s=4s^2$ for $1\leq s\leq d$. Every node, as well as zero, gives a valid count $J=4d^2-y$. For polynomials $f$ of degree at most $d$,
\begin{equation}
 f(0)=\sum_{i=0}^d\lambda_i f(y_i),\qquad
 \lambda_i=\prod_{k\ne i}\frac{y_k}{y_k-y_i}.
 \label{eq:delivery-nodes}
\end{equation}
Set $\lambda_i^\pm=\max(\pm\lambda_i,0)$ and $A=\sum_i\lambda_i^+$. Since $\sum_i\lambda_i=1$ and $\lambda_0>0$, we have $A=1+\sum_{s=1}^d\lambda_s^-$. Factoring $s^2-k^2$ gives
\begin{align}
 |\lambda_s|&=\frac{2(d!)^2}{(d-s)!(d+s)!(4s^2-1)}
 \leq\frac{2}{4s^2-1},\quad 1\le s\le d,\\
 A&\leq 1+\sum_{s=1}^d\left(\frac1{2s-1}-\frac1{2s+1}\right)\nonumber\\
 &=2-\frac1{2d+1}<2 .
 \label{eq:delivery-mass}
\end{align}
Split the signed weights and add a common unit mass at $1$ before normalizing. With $\delta_y$ denoting a point mass, the laws $\nu^P,\nu^Q$ of $y$ specifying $P_d$ and $Q_d$ in~\eqref{eq:block-state} are
\begin{equation}
 \nu^P=\frac{\delta_1+\sum_i\lambda_i^+\delta_{y_i}}{A+1},\quad
 \nu^Q=\frac{\delta_1+\delta_0+\sum_i\lambda_i^-\delta_{y_i}}{A+1}.
 \label{eq:delivery-laws}
\end{equation}
The corresponding block probabilities are $\pi_J=\nu^P(4d^2-J)$ or $\nu^Q(4d^2-J)$. Equation~\eqref{eq:delivery-nodes} gives normalization and matching moments of $y$, hence of $J$, through order $d$. The added common mass ensures that $\nu^Q(1)=\nu^Q(0)=1/(A+1)$.

Among $r\leq d$ given blocks, the probability of a particular pattern with $s$ odd blocks is
\begin{equation}
 \begin{gathered}
 \frac{\EE[(J)_s(B-J)_{r-s}]}{(B)_r},\\
 (z)_s=z(z-1)\cdots(z-s+1),\quad (z)_0=1 .
 \end{gathered}
 \label{eq:delivery-patterns}
\end{equation}
The numerator depends only on the matched moments. Each block choice fixes all occupations within that block. Since distinct determinants require at least $b>d$ replacements, their cross terms vanish in every reduced matrix through order $d$. This proves the full reduced-state matching. Sharp energy and normal ordering as in~\eqref{eq:moment-order} give the work-moment claim.

In $P_d$ the count obeys $J\leq(B-1)/2$. The common first moment therefore gives $q_{\rm b}<1/2$ for both states. Equations~\eqref{eq:band-minimum} and~\eqref{eq:band-law} fix the work laws at every mean optimum. The only negative outcome comes from $y=0$ in $Q_d$, with probability $1/(A+1)>1/3$. Complementation sends $y$ to $1-y$, so the only complementary pair present in $Q_d$ is $0,1$. Equation~\eqref{eq:complement-mass} yields $c=2/(A+1)>2/3$. Lemma~\ref{lem:work-reflection} now excludes every positive target at confidence $0.90$.
\end{proof}

The confidence level can be any $\alpha>(3+\sqrt5)/6$ up to one. The lower bound $N/(2B)$ is extensive at fixed $d$, with a coefficient that decreases as $d$ increases. The eleven-block example uses fewer blocks than this construction at $d=2$.

\subsection{What changes when a binary record is available?}\label{sec:feedback}

Measurement-assisted work extraction has been studied for mean ergotropy~\cite{Francica2017}, collective sign measurements~\cite{JaseemMukherjee2023} and the value of retaining a binary record~\cite{Akoramurthy2026}. We compare two uses of the same collective measurement. How much work can we guarantee if we retain the record, and how much if we discard it?

\begin{proposition}[Delivery with a binary record]\label{prop:binary-delivery}
Consider the preparations in Eq.~\eqref{eq:eleven-laws} and Theorem~\ref{thm:availability}. After the first energy measurement, measure whether $K$ exceeds $N/2$. Conditional on the result, one of two orbital permutations delivers at least $b/2$ on every run. If the result is discarded after the same L\"uders measurement, the reliable work at $90\%$ confidence remains zero for $Q_\star$ and $Q_d$.
\end{proposition}
\begin{proof}
The measurement commutes with $H_{\rm b}$. There is no tie on the input support since $B$ is odd and $K=bJ$. Place the even modes in the lower band when $K<N/2$ and the odd modes there otherwise. The final high-band occupation is $\min(K,N-K)$, hence
\begin{equation}
 w_{\rm fb}=\left|N/2-K\right|=b\,|B/2-J|\geq b/2 .
 \label{eq:delivery-feedback}
\end{equation}
For the discarded record let $\mathcal D$ be the nonselective projection onto the two branches. Conjugation sends $K$ to $N-K$ and exchanges the two branches on the tie-free support. Thus $(\mathcal D\rho)^{\rm c}=\mathcal D(\rho^{\rm c})$ there. Contractivity of trace distance gives
\[
 D_{\rm tr}\bigl(\mathcal D\rho,(\mathcal D\rho)^{\rm c}\bigr)
 \leq D_{\rm tr}(\rho,\rho^{\rm c}).
\]
The first energy is sharp, so Lemma~\ref{lem:work-reflection} applies to the measured state with the same initial energy. The same upper bound on the probability of positive work therefore holds after the record is discarded.
\end{proof}

For $Q_\star$ the outputs with feedback are $b/2$ and $5b/2$ with probabilities $2/3$ and $1/3$. Choosing the wrong permutation reverses the work sign. If this is the only error and has probability $\epsilon_{\rm fb}$, the probability of delivering at least $b/2$ is $1-\epsilon_{\rm fb}$. The protocol requires a collective threshold measurement even though the record has only two possible values.

\subsection{Delivery on the original ladder}

The separation at fixed confidence without feedback also holds for the paired ladder $H_0$. Swap the even orbital of pair $j+N/2$ with the odd orbital of pair $j$ for each $0\leq j<N/2$. The net number of particles transferred downhill is $N/2-bJ$, since each upper pair initially has one particle. Each swap spans an energy difference $N/[2(N-1)]$, giving
\begin{equation}
 w=\frac{Nb}{2(N-1)}\left(\frac B2-J\right).
 \label{eq:delivery-ladder}
\end{equation}
The preparations $P_\star,P_d$ thus deliver at least $\tfrac{Nb}{4(N-1)}$ under this permutation. The bound on positive work for $Q_\star,Q_d$ is independent of $h$. In each pair the two inputs still have the same sharp energy and unrestricted ergotropy, and the reduced-matrix argument still applies. The conclusion about \emph{every} mean optimizer in Theorem~\ref{thm:availability} uses the flatness of the bands.

Dephasing in the occupation basis preserves these permutation laws. The equally weighted complementary counts in $Q_\star$ and $Q_d$ still give a component whose work distribution is symmetric about zero under any drive. This suffices to exclude every positive target at $90\%$ confidence. Such dephasing can change the unrestricted ergotropy.

\section{Input risk at a prescribed minimum mean}\label{sec:risk}

The identity drive avoids work input by delivering zero on every run. How much risk can we avoid if we must retain a fraction $a$ of the maximum mean? On the paired ladder of Sec.~\ref{sec:pair}, setting $a=1$ fixes the input risk at $1/4$ for $C$ and zero for $D$. We ask how far this gap can narrow near the optimum and how it scales with battery size.

For preparation $X$ write $M_X$ for the maximum mean at the specified endpoint $H$. We leave the dependence of $M_X$, $R_X$ and $\mathcal R_X$ on $H$ implicit. For $M_X>0$ define
\[
 t_X(U)=\frac{\langle w\rangle_X(U)}{M_X},\qquad
 \mathcal R_X(a,N)=\min_{U:\,t_X(U)\geq a}R_X(U).
\]
Here $0<a\leq1$ is the required fraction and $t_X(U)$ is the fraction achieved by the chosen drive. For now we use a single drive fixed before the run.

\subsection{How far can the risk fall near the optimum?}

For $C$ and $D$ on $H_0$ the entire mean-work function is the same. Write $t=t_C(U)=t_D(U)$. Express the work in units of the largest possible energy drop by setting $Y=(N-1)w/\Delta$. Both $t$ and $Y$ lie in $[-1,1]$. At a mean optimum, the all-odd component of $C$ reaches the highest energy with certainty. Away from the optimum we can still bound the input risk by a polynomial in $t$,
\begin{equation}
 R_C(U)\geq\max\{0,G(t)\},\quad G(t)=(-t+4t^2-t^3)/8.
 \label{eq:cubic}
\end{equation}
To prove this bound, use $\phi(y)=-y(1-y)^2/4$, which satisfies $\phi(y)\leq\mathbf{1}_{\{y<0\}}$ on $[-1,1]$. For sharp initial energy, Eq.~\eqref{eq:moment-order} shows that the expectation of a cubic involves at most three creation and three annihilation operators per term. No such term can couple $E$ and $O$, which differ by $N\geq4$ replacements. We can therefore average $\phi(Y)$ over the two branches with weights $3/4$ and $1/4$, even though $C$ is coherent.

By the complementary-minor identity in Lemma~\ref{lem:work-reflection}, the work distributions for $E$ and $O$ are reflections of each other. Thus $\EE_C Y=\tfrac12\EE_E Y$. Since $Y=w/(2M_0)$, we also have $\EE_C Y=t/2$, so $\EE_E Y=t$. For this fixed drive,
\[
 R_C(U)\geq\EE_E\big[\tfrac34 \phi(Y)+\tfrac14 \phi(-Y)\big]
          =\EE_E G(Y)\geq G(t),
\]
where the last step uses convexity of $G$ on $[-1,1]$. Since $G$ is increasing on $[0.9,1]$, every drive retaining at least $90\%$ of the maximum mean has risk at least $1611/8000\simeq20.14\%$ on $C$. Sorting delivers $M_0$ on $D$ with certainty. The gap therefore persists even if we allow a $10\%$ reduction in the mean.

\subsection{Resolving the occupation of the top mode}

On the ideal ladder the first energy measurement leaves both preparations pure. To see what changes when it resolves a single occupation, raise the energy of the highest odd mode by $0<\delta\leq(N-1)/16$ in unscaled units and restore unit bandwidth. The endpoint becomes
\[
 H_\delta=\frac{(N-1)H_0+\delta n_{2N-1}}{s_\delta},
 \qquad s_\delta=N-1+\delta .
\]
The first measurement now reveals whether the top mode is occupied. For both preparations the probabilities of finding that mode empty or occupied are $p=3/4$ and $q=1/4$, respectively. Each conditional state is pure. Thus the two nonselective states have the same eigenvalues $(p,q,0,\ldots)$, energy histogram and one-body matrix~\eqref{eq:gamma}. They also have equal ergotropy. Assigning weights $p,q$ to the ground and first excited energies gives $(\Delta+q\delta-q)/s_\delta$ after measurement, compared with $(\Delta+q\delta)/s_\delta$ before measurement~\cite{Francica2020}.

The split leaves the optimal subspaces unchanged, and the common maximum mean becomes $M_\delta=\Delta/(2s_\delta)$. At every mean optimum the top mode is empty at both endpoints for $E$ and filled at both endpoints for $O$. The shift therefore cancels in each branch, giving $w=\pm\Delta/s_\delta$ with probabilities $p,q$, respectively. For $D$ the shift adds at most $\delta$ to the final unscaled energy, so Eq.~\eqref{eq:sector} gives
\[
 w\geq\frac{\lceil k^2/2\rceil-\delta}{s_\delta}
 \geq M_\delta/8>0 .
\]
Sorting fixes the shifted orbital, so $D$ still delivers the maximum mean $M_\delta$ with certainty.

For a general drive write $t_\delta=t_C(U)=\langle w\rangle_C(U)/M_\delta$ on $H_\delta$. The measured $O$ branch starts $\Delta$ unscaled units below the highest energy. To avoid a loss it must finish at least that far below it. Let $S_O$ denote this nonnegative final shortfall, in unscaled units. The two evolved one-body projectors sum to the identity, so the two branch means are opposite. Their weighted mean is $\langle w\rangle_C(U)=(p-q)\langle w\rangle_E(U)$. Hence
\[
 \EE_O S_O=\Delta+s_\delta\langle w\rangle_O(U)
           =(1-t_\delta)\Delta .
\]
Markov's inequality gives $\Pr_O(S_O\geq\Delta\mid U)\leq1-t_\delta$. The $O$ branch alone therefore implies
\[
 R_C(U)\geq q\max(0,t_\delta).
\]
For $t_\delta\geq0.9$ the risk is at least $22.5\%$. The two finite-size bounds pertain to different energy measurements and need not be tight.

The remaining degeneracy matters. For a fully nondegenerate many-body energy spectrum the initial energy histogram specifies the entire nonselective state. Matching that histogram then gives identical work laws for every common drive.

\subsection{Matching higher moments on the ladder}

Every drive that maximizes the mean for $C$ on the ideal ladder sends its all-odd component to the highest energy. We will assign that component a small probability in just one member of a matched pair. All other components of both states will yield strictly positive work. To do so, use the block states of Eq.~\eqref{eq:block-state} with $\EE J=B/4$ and $b$ a multiple of four. Their one-body matrix is Eq.~\eqref{eq:gamma}. At every mean optimum the $K=bJ$ particles initially in odd modes occupy high modes. Every sector with $K=\kappa\leq 2N/7$ delivers strictly positive work, since
\begin{equation}
 F_N(\kappa)\geq N^2/4-N\kappa+\kappa^2/2\geq N^2/196.
 \label{eq:safe}
\end{equation}
The all-odd determinant, with $K=N$, must instead fill the entire high subspace. More generally, $F_N(\kappa)\geq0$ for every populated sector is necessary and sufficient for zero risk at every optimizer. Indeed, if $F_N(\kappa)<0$, a permutation within each output subspace can send a supported determinant in that sector to a configuration of maximum energy in the sector. All other determinants go to orthogonal configurations, so their amplitudes cannot cancel this contribution to the loss probability.

For example, the following seven-block preparations $P_{\mathrm{L},7},Q_{\mathrm{L},7}$ have $\EE J=7/4$ and $\EE J^2=7/2$.
\begin{center}
\setlength{\tabcolsep}{4pt}
\begin{tabular}{@{}crrrrc@{}}
\toprule
& $J=0$ & $J=1$ & $J=2$ & $J=7$ & \shortstack{\strut Input risk at every\\mean optimum}\\
\colrule
$P_{\mathrm{L},7}$ & $1/8$ & $0$ & $7/8$ & $0$ & $0$\\
$Q_{\mathrm{L},7}$ & $0$ & $7/24$ & $7/10$ & $1/120$ & $1/120$\\
\botrule
\end{tabular}
\end{center}
The two states have identical one- and two-body matrices, so Eq.~\eqref{eq:moment-order} gives equal means and variances under every common drive. At a mean optimum only the $J=7$ branch of $Q_{\mathrm{L},7}$ can require work input. Its probability is $1/120$.

For any fixed integer $d\geq1$ we can produce a risk $\epsilon_d>0$ independent of the block size. For this family, denoted $P_{\rm L},Q_{\rm L}$, take $B=7d$ and $b>d$ a multiple of four. For $P_{\rm L}$ let $J=d+\mathrm{Binomial}(d,3/4)$, with positive masses $p_i$ for $d\leq i\leq2d$. Then $\EE J=B/4$. For $Q_{\rm L}$ we put mass at $B$ and adjust the original masses to keep the first $d$ moments unchanged. Let $\ell_i(x)$ be the Lagrange basis polynomials on $d,\ldots,2d$. Set
\[
 \begin{gathered}
 \epsilon_d=\tfrac12\min_{i:\,\ell_i(B)>0} p_i/\ell_i(B),\\
 \pi_B^Q=\epsilon_d,\qquad \pi_i^Q=p_i-\epsilon_d\ell_i(B).
 \end{gathered}
\]
All other masses vanish. The choice of $\epsilon_d$ keeps the adjusted masses positive. For every polynomial $f$ of degree at most $d$, the difference between the two expectations of $f(J)$ is proportional to $f(B)-\sum_i\ell_i(B) f(i)=0$. This gives normalization and matching moments. Section~\ref{sec:blocks} then gives identical reduced matrices and work moments through order $d$. Both pure states have the same sharp energy and ergotropy.

All original nodes obey $bJ\leq2N/7$. Every mean optimizer therefore gives strictly positive work on $P_{\rm L}$ and input risk exactly $\epsilon_d$ on $Q_{\rm L}$. Here a single all-odd component fixes the risk at maximum mean. The complementary counts in Theorem~\ref{thm:availability} serve a different purpose. They bound the probability of positive work even when the mean is unconstrained.

\subsection{Growing a single correlated region}\label{sec:growth}

Keep the number of blocks $B$ fixed and increase the block size $b$. Consider $X=C$ (one block), $Q_{\mathrm{L},7}$ or $Q_{\rm L}$. The all-odd determinant $O$ has weight $\epsilon=1/4$, $1/120$ or $\epsilon_d$, respectively. Does lowering the required fraction $a$ help as $N=Bb$ grows?

Sorting gives risk $\epsilon$ because it requires input only on $O$. For any fixed $0<a\leq1$, this risk is asymptotically optimal among single drives. In fact,
\begin{equation}
 \begin{gathered}
 \big(\sqrt\epsilon-\sqrt{e_N}\big)_+^2\leq\mathcal R_X(a,N)\leq\epsilon,\\
 e_N=\exp\!\left[-\frac{2}{N}\left(\frac{a\Delta}{N-1}\right)^2\right],
 \end{gathered}
 \label{eq:retained}
\end{equation}
where $(x)_+=\max(x,0)$. Sorting gives the upper bound. To prove the lower bound for every admissible $U$, first consider the evolution of $O$ alone. The common one-body matrix~\eqref{eq:gamma} gives $t_X(U)=t_C(U)=t$. As in the derivation of Eq.~\eqref{eq:cubic}, the mean energy gain of the battery on $O$ is
\[
 -\langle w\rangle_O(U)=\frac{t\Delta}{N-1}
 \geq \frac{a\Delta}{N-1}.
\]
This gain grows linearly with $N$. To avoid input, the final energy must fall below its mean by at least this amount.

To bound that probability, let $W$ have as columns the $N$ orthonormal occupied orbitals of the evolved determinant. Its measured energy $f$ has moment-generating function $\det(W^\dagger e^{\lambda h_0}W)$~\cite{Klich2002}. Hadamard's inequality bounds the determinant by the product of its diagonal entries. Each entry is the moment-generating function of a one-particle energy in $[0,1]$, and the corresponding means sum to $\EE_O f$. Centering and applying Hoeffding's lemma to each factor gives
\[
 \EE_O e^{\lambda(f-\EE_O f)} \leq e^{N\lambda^2/8}.
\]
Optimizing over $\lambda<0$ then yields $\Pr_O(w\geq0\mid U)\leq e_N$.

The preparation $X$ is coherent, so we must still account for interference with the other components. The evolved states $V_U\ket X$ and $V_U\ket O$ retain overlap of magnitude $\sqrt\epsilon$. Split their inner product between the loss subspace ($f>E_i$) and its orthogonal complement. Cauchy--Schwarz bounds the two contributions by $\sqrt{R_X(U)}$ and $\sqrt{e_N}$, respectively. Thus
\[
 \sqrt\epsilon\leq \sqrt{R_X(U)}+\sqrt{e_N},
\]
which proves Eq.~\eqref{eq:retained}. Since $e_N\to0$, allowing any fixed positive fraction of the maximum mean leaves the same limiting risk. The partners $D$, $P_{\mathrm{L},7}$ and $P_{\rm L}$ have zero minimum risk at every size.

For $C$ on $H_\delta$, the first measurement separates the branches, so the $O$ branch contributes directly to the risk. The same concentration argument, with the rescaled gain $t_\delta\Delta/s_\delta$, gives
\[
 \mathcal R_C(a,N)\geq
 q\left[1-\exp\!\left(-\frac{2}{N}
                  \left(\frac{a\Delta}{s_\delta}\right)^2\right)\right].
\]
Sorting gives risk $q$, so the minimum cat state risk tends to $1/4$ on both ladders for every fixed $a>0$.

\subsection{Randomizing the drive}

Suppose we choose the drive at random before each run, independently of the battery, and require only that the ensemble mean reach $aM_X$. We can now use the identity on some runs. In particular, sorting with probability $a$ and doing nothing otherwise gives risk $a\epsilon$ for the ideal ladder families above.

To bound the risk from below, fix ${0<\eta<a}$. Let $u$ be the probability of choosing a drive with $t_X(U)\geq\eta$. Since $t_X(U)\leq1$, the mean constraint implies
\[
 a\leq u+(1-u)\eta,\qquad
 u\geq\frac{a-\eta}{1-\eta}.
\]
For drives with $t_X(U)\geq\eta$, Eq.~\eqref{eq:retained} applies with $a$ replaced by $\eta$. Taking $N\to\infty$ at fixed $\eta$ bounds the limit inferior of the risk from below by $\epsilon(a-\eta)/(1-\eta)$. Sending $\eta\downarrow0$ shows that the minimum ensemble risk tends to $a\epsilon$. For the split cat, averaging $R_C(U)\geq q\max(0,t_\delta)$ already gives the lower bound $aq$ at finite size, attained by the same mixture.

\subsection{Repeating independent cells}

We now return to a single global mean optimizer ($a=1$) on the ideal ladder and change how the battery grows. Which fluctuations can sustain a nonzero input risk? For a sharp initial energy $E_i=N/2$ and the one-body matrix~\eqref{eq:gamma}, Eq.~\eqref{eq:sector} implies that input is possible only for $K>z_*N$, where $z_*=1-1/\sqrt2$. At a mean optimum, distinct values of $K$ map to distinct high-mode counts. Their projectors commute with $H_0$, so their contributions to the measured probabilities add. Since $\EE K=N/4$, the one-sided variance bound with $c_*=z_*-1/4>0$ gives
\begin{equation}
 R_X(U)\leq\Pr(K>z_*N)\leq
 \frac{\Var K}{\Var K+c_*^2N^2}.
 \label{eq:variance}
\end{equation}
Thus a risk bounded away from zero requires $\Var K$ of order $N^2$.

\begin{figure*}[t]
 \centering\includegraphics[width=0.9\textwidth]{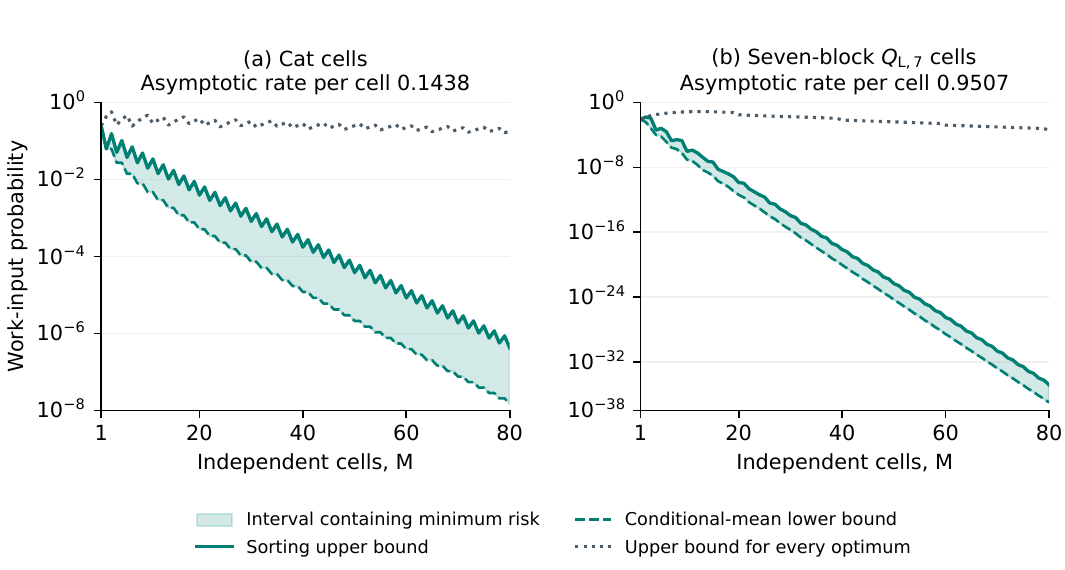}
 \caption{Input risk on the ideal ladder for $M$ independent cells, with logarithmic probability scales. Each cell contains (a) a cat state or (b) the seven-block state $Q_{\mathrm{L},7}$. The shaded interval contains the minimum risk $r_M$ over global mean optimizers. Its dashed and solid boundaries are $\EE[(2Z_M-1)_+]$ and the sorting risk $p_M$ in Eq.~\eqref{eq:regions}. The dotted curve is $\Pr(Z_M>z_*)$, an upper bound for every mean optimizer from Eq.~\eqref{eq:variance}. The curves follow from the cell count laws. The rates above the panels refer to Eq.~\eqref{eq:rate}.}
 \label{fig:regions}
\end{figure*}

For independent cells of a fixed size, count variances add and grow at most linearly with $N$. The risk must then vanish at every mean optimum. We can also determine how quickly the \emph{minimum} risk falls.

Place $M$ independent, identically prepared cells on a single global ladder. Each contains $B$ blocks of fixed size $b$ (a multiple of four) in the state~\eqref{eq:block-state} with count law $\pi$. We have $N=MBb$ and still allow all global orbital rotations. Let $J_i$ count the odd blocks in cell $i$, and suppose $\EE J_i=B/4$ and $\pi_B>0$. Write
\[
 Z_M=\frac{K}{N}=\frac{1}{MB}\sum_{i=1}^{M}J_i,\qquad
 p_M=\Pr(Z_M>1/2).
\]
The minimum risk $r_M=\mathcal R_X(1,N)$ for this product preparation $X$ satisfies
\begin{equation}
 \frac{p_M}{MB}\leq\EE[(2Z_M-1)_+]\leq r_M\leq p_M .
 \label{eq:regions}
\end{equation}
To prove this, decompose the state into sectors of fixed $Z_M=z$. This is a decomposition of the work probabilities at a mean optimum and requires no additional measurement. Symmetry among cells and among blocks within a cell gives every odd mode conditional occupation $z$. The conditional one-body matrix is diagonal since $b\geq4$. At any mean optimum the final one-body matrix in this sector is $(1-z)L+z(I-L)$. Thus the normalized work $Y$ has conditional mean $1-2z$. Since $Y\geq-1$, we have
\[
 \Pr(Y<0\mid Z_M=z,U)\geq (2z-1)_+ .
\]
Averaging gives the middle inequality in Eq.~\eqref{eq:regions}. On $Z_M>1/2$, the integer $2\sum_iJ_i-MB$ is at least one, proving the first inequality. Sorting realizes $Y=1-2Z_M$ exactly and gives the upper bound.

The bounds differ by at most a factor $MB$, so $r_M$ has the same exponential rate as the probability $p_M$ that a majority of blocks are odd. Cram\'er's theorem~\cite{DemboZeitouni1998} gives
\begin{equation}
 \lim_{M\to\infty}-\frac1M\log r_M=
 \sup_{\theta\geq0}\left\{\frac{\theta}{2}
       -\log\sum_{j=0}^B\pi_j e^{\theta j/B}\right\}>0 .
 \label{eq:rate}
\end{equation}
For independent cat cells this rate is $\log(2/\sqrt3)$. Risk remains positive at finite $M$, since every cell can be all odd. The exponential rate in Eq.~\eqref{eq:rate} is for the minimum risk. Even the largest risk over mean optimizers tends to zero by Eq.~\eqref{eq:variance}.

A product of matched partners supported on $J\leq2B/7$ in each cell delivers strictly positive work at every mean optimum by Eq.~\eqref{eq:safe}. The products preserve reduced-state matching. Terms changing the particle number in a cell have zero expectation, and the remaining monomials factor into matched cell expectations. Figure~\ref{fig:regions} compares independent cat cells with the seven-block $Q_{\mathrm{L},7}$ cells. This suppression complements the reduction of fluctuations possible through collective processing of independent copies~\cite{PerarnauLlobetUzdin2019}.

\section{Discussion}\label{sec:discussion}
The one-body density matrix tells us how to maximize the mean work by sending the most occupied orbitals to the lowest energies. Individual transfers depend on how many of those orbitals are occupied together. Even knowing every particle reduced density matrix through a fixed order can leave the risk of work input undetermined at every mean optimum.

A run with zero work avoids input but misses every positive delivery target. For the pairs in Sec.~\ref{sec:delivery}, particle--hole reflection limits the probability of positive work even when we optimize the drive separately for the less reliable preparation. A collective measurement supplies enough information to choose which set of orbitals to send to low energies. Discarding the record leaves the obstruction in place.

For the ladder families of Sec.~\ref{sec:risk}, increasing the size of a fixed number of correlated blocks preserves a finite input risk for one partner. The risk persists for any fixed positive fraction of the maximum mean when a single drive must meet the constraint. For independent cells with $\pi_B>0$, the minimum risk at maximum mean decays exponentially with the number of cells, even under global quadratic control. The matched partners supported on $J\leq 2B/7$ have zero risk at every mean optimum.

The oscillator trajectories show how intermediate readouts can change transfer probabilities and how the controller can return energy to the battery. To extend these single-stroke results to a complete cycle, one would need to specify how to prepare the states, implement the collective measurements and reset the memory, and account for their energetic costs.

\smallskip
\noindent\emph{Use of AI.} We used OpenAI Codex to edit the manuscript, check notation, write code for numerical calculations and review the mathematical arguments.

\renewcommand{\bibfont}{\small\setlength{\baselineskip}{10pt}}
\bibliographystyle{unsrt}
\bibliography{bibliography}
\end{document}